\documentclass{appolb}
\usepackage{graphicx}
\usepackage{amsmath}
\usepackage{amssymb}
\usepackage{standalone}
\usepackage{tikz}
\usepackage[backend=biber, style=numeric, maxnames=3, minnames=1,sorting=none]{biblatex}
\usepackage{slashed}
\usepackage[compat=1.1.0]{tikz-feynman}
\usetikzlibrary{decorations.markings}
\usetikzlibrary{intersections}
\usetikzlibrary{calc}
\usetikzlibrary{decorations.pathmorphing, arrows.meta}
\usepackage[absolute,overlay]{textpos}
\begin{document}
\title{Searching for the Odderon in diffractive $\pi^+\pi^-$ production%
 \thanks{Presented at ``Diffraction and Low-$x$ 2026'', Kalamata (Greece), Sept. 6-12, 2026.}%
}
\author{Nicolas Crépet\\
  \address{Université Paris-Saclay, CNRS/IN2P3, IJCLab,\\
F-91405 Orsay, France
}
}
\maketitle
\begin{abstract}
  At high energies, the scattering amplitude of diffractive processes involves the
  exchange of a Pomeron, which carries vacuum quantum numbers, in the t-channel. Another
  theoretically predicted contribution to this amplitude is the Odderon, which possesses negative C-parity.
  Despite its similarity to the Pomeron, the Odderon remains elusive in many experimental
  channels. In the diffractive production of a pion pair, the C-parity of the system
  is not fixed, thereby allowing both
  Pomeron and Odderon contributions.
  In this regime, shockwave effective theory is used to compute the interaction between
  the hadronic target and the photonic probe, which splits into a color dipole. However,
  for involved Feynman diagrams such as the process studied here, computational complexity
  grows rapidly. To address this, a Mathematica add-on for FeynCalc has been developed to
  automate the computation of arbitrary diagrams within the shockwave formalism. In these
  proceeding, we present the architecture and workflow of this package.
\end{abstract}

\section{Introduction}

Prior to the advent of QCD, Regge theory predicted that the total cross-section of
hadronic collisions rises as the center-of-mass energy $s^{\alpha(0)-1}$, with
$\alpha(0)$ the Regge pole trajectory intercept, or Pomeron and Odderon exchanges \cite{Forshaw_Ross_2023}. This was then confirmed
experimentally, measuring the so called soft Pomeron intercept $\alpha_{\mathbb{P}}=1+0.0808$. While the
Pomeron is carrying the quantum numbers of the vacuum, the Odderon is its
partner, with an odd C-parity. The Odderon should be observed in the difference between
$pp$ and $p\bar{p}$ scattering, and first cues of its existence were observed at the
TOTEM and D0 collaborations \cite{PhysRevLett.127.062003}.

In QCD, the framework of Mueller's dipole model is often used to describe
high-energy diffractive collisions.
In this framework, an incoming virtual or quasi-real photon fluctuates into a
quark--antiquark color dipole, which undergoes successive gluon emissions prior to
scattering off the hadronic target. In this approach, the leading logarithms $\alpha_S
\ln(x)$ (where $x$ is the usual fraction of the dipole momentum carried by the gluons),  gluons are resummed in the
Balistky--Kovchegov evolution equation. Within this formalism, the Pomeron ($\mathcal{P}$)
and the Odderon ($\mathcal{O}$)
correspond to the C-even and C-odd (or symmetric and antisymmetric) parts of the dipole
operator, $\mathcal{U}$, defined in equation \eqref{eq:dipole},
each evolving in a coupled evolution equation system \cite{Kovchegov:2003dm}:
\begin{align}
  \frac{\partial \mathcal{O}(\vec{x}_0,
  \vec{x}_1, Y)}{\partial
  Y} &= \frac{\alpha_S N_c}{2\pi^2}\int d^2 \vec{x}_2
  \frac{x_{01}^2}{x_{02}^2 x_{12}^2}\left[
    \mathcal{O}(\vec{x}_0,\vec{x}_2, Y)\right.
    +\mathcal{O}(\vec{x}_2,\vec{x}_1, Y)
    - \mathcal{O}(\vec{x}_0,\vec{x}_1, Y)\\
    &-\mathcal{P}(\vec{x}_0,\vec{x}_2, Y)
    \mathcal{O}(\vec{x}_2,\vec{x}_1, Y)
    -\left.\mathcal{O}(\vec{x}_0,\vec{x}_2, Y)
  \mathcal{P}(\vec{x}_2,\vec{x}_1, Y) \right]\notag\\
  \frac{\partial \mathcal{P}(\vec{x}_0,
  \vec{x}_1, Y)}{\partial
  Y} &= \frac{\alpha_S N_c}{2\pi^2}\int d^2 \vec{x}_2
  \frac{x_{01}^2}{x_{02}^2 x_{12}^2}\left[
    \mathcal{P}(\vec{x}_0,\vec{x}_2, Y)\right.
    +\mathcal{P}(\vec{x}_2,\vec{x}_1, Y)
    - \mathcal{P}(\vec{x}_0,\vec{x}_1, Y)\\
    &-\mathcal{P}(\vec{x}_0,\vec{x}_2, Y)
    \mathcal{P}(\vec{x}_2,\vec{x}_1, Y)
    -\left.\mathcal{O}(\vec{x}_0,\vec{x}_2, Y)
  \mathcal{O}(\vec{x}_2,\vec{x}_1, Y) \right],\notag
\end{align}
with $x^2_{ij} = (\vec{x}_i-\vec{x}_j)^2$.

\section{The Odderon in $\pi^+\pi^-$ production}
\begin{figure}[htb]
  \centering
  \begin{tikzpicture}[scale=1, transform shape]
  \begin{feynman}
    \vertex at (0,-2.5) (i2) {\(A\)};
    \vertex at (4,-2.5) (f2) {\(A\)};

    \vertex at (1,0) (v1);
    \vertex at (2.4,-2.5) (v2);

    \begin{scope}[shift={(2.4,-1.25)}]
      \vertex at (0.0,0.0) [blob] (interactionBlob) {};

      \vertex at (1.5,.5) (piPlus) {\(\pi^+\)};
      \vertex at (1.5,-.5) (piMinus) {\(\pi^-\)};
    \end{scope}

    \diagram* {
      (i2) -- [fermion, double] (v2) -- [fermion, double] (f2),
      (v1) -- [photon, edge label=\(\gamma\)] (interactionBlob),
      (v2) -- [scalar, edge label=\(\mathbb{P} \text{, } \mathbb{O}\text{, }\gamma\)]
      (interactionBlob),
      (interactionBlob) -- [charged scalar] (piPlus),
      (interactionBlob) -- [anti charged scalar] (piMinus),
    };
  \end{feynman}
\end{tikzpicture}
  \caption{
    Schematic representation of exclusive diffractive $\pi^+\pi^-$ production via
    Pomeron or Odderon exchange.
  }
  \label{fig:pipi_prod}
\end{figure}
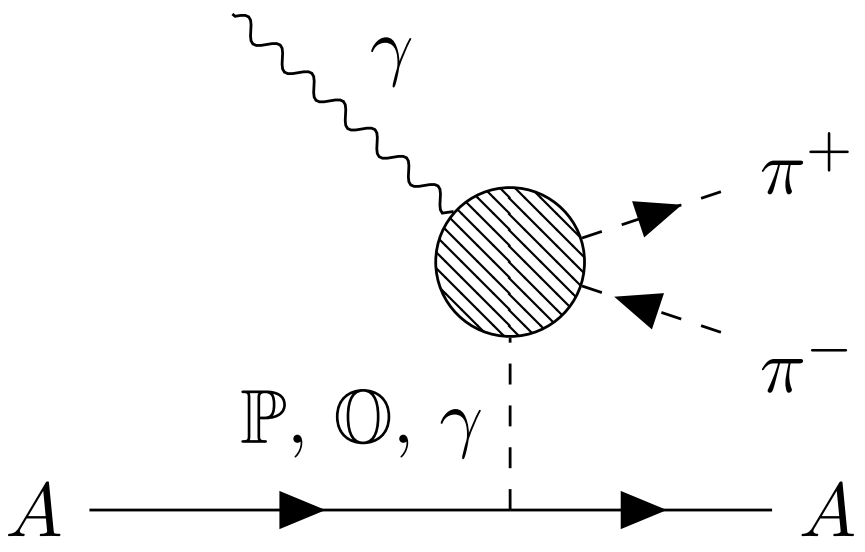

We consider the exclusive diffractive production of $\pi^+\pi^-$, separated by a large
rapidity gap from the target. The pair can have
both positive and negative C-parity, whereas the incident photon can have negative C-parity.
This implies that this process allows for the exchange of both positive and negative
C-parities in the t-channel, i.e. both the Pomeron and the Odderon. Consequently,
 charge-asymmetric observables can be constructed sensitive to Pomeron--Odderon interference,
thereby enhancing the Odderon signal.Fig.~\ref{fig:pipi_prod} represents a schematic
diagram of such a process.

\subsection{The shockwave formalism}
To evaluate the $\gamma\to\pi^+\pi^-$ scattering amplitude, we employ the shockwave
effective field theory \cite{McLerran:1994vd,Balitsky:1995ub}. Under a large longitudinal Lorentz boost, the target nucleus
contracts along the light-cone direction $x^+$\footnote{We use lightcone coordinate where
$x^\mu = x^+ n_1^\mu+x^- n_2^\mu+x_\perp^\mu$. With $x^\pm = \frac{x^0\pm x^3}{\sqrt{2}}$, and $n_1$,$n_2$ two Sudakov vectors such as $n_1^2=n_2^2=0$ and $n_1\cdot n_2=1$. Finally, we will use the following notation for euclidian vector: $|\vec{x}|^2 = -x_\perp^2$} into
a thin pancake, acting as an external
classical color field. Introducing a longitudinal momentum cutoff parameterized by a
rapidity divide $\eta$ (with $e^\eta \ll 1$), the gluon gauge field $\mathcal{A}^{\mu
a}(k^+, k^-, k_\perp)$ is separated into fast quantum fluctuations $A^{\mu a}_\eta$ and a slow classical
background field $b^{\mu a}_\eta$:
\begin{equation}
  \mathcal{A}^{\mu a}(k^+, k^-, k_\perp)
  = A^{\mu a}_\eta\big(|k^+| > e^\eta p_\gamma^+, k^-, k_\perp\big)
  + b^{\mu a}_\eta\big(|k^+| < e^\eta p_\gamma^+, k^-, k_\perp\big).
\end{equation}
In the eikonal approximation, the classical background field is localized at $x^+ = 0$,
\begin{equation}
  b^\mu(x) \approx \delta(x^+)\mathbf{B}(\vec{x}) n_2^\mu,
\end{equation}
and its multiple interactions with fast partons traversing the shockwave are resummed
into path-ordered light-like Wilson lines at fixed transverse position $\vec{x}$ convoluted over transverse coordinates:
\begin{equation}
  V(\vec{x}) = \mathrm{P}\exp\left[ i g \int \mathrm{d}z^+ \, b^-(\vec{x}) \right].
\end{equation}

At leading order in the dipole picture, the scattering amplitude factorizes into a
perturbatively calculable impact factor $\Phi^\eta(\vec{x}_1, \vec{x}_2)$ and a
non-perturbative target matrix element of Wilson lines:
\begin{equation}
  \mathcal{A}^\eta = -N_c\int \mathrm{d}^2\vec{x}_1 \, \mathrm{d}^2\vec{x}_2 \,
  \Phi^\eta(\vec{x}_1, \vec{x}_2)
  \left\langle P' \left| \mathcal{U}_{12}\right| P \right\rangle.
\end{equation}
Where the dipole operator is defined as:
\begin{equation}
  \mathcal{U}_{12} = \mathcal{U}(\vec{x}_1,\vec{x}_2)= 1- \frac{1}{N_c} \mathrm{Tr}\left(
  V_{\vec{x}_1} V^\dagger_{\vec{x}_2} \right)
  \label{eq:dipole}
\end{equation}
We can then isolate the Pomeron and Odderon dipole operator:
\begin{align}
  &\mathcal{P}_{12} = \frac{\mathcal{U}_{12} + \mathcal{U}_{21}}{2},
  & \mathcal{O}_{12} = \frac{\mathcal{U}_{12} - \mathcal{U}_{21}}{2i}.
\end{align}
\subsection{Automation}
The computation in the shockwave formalism is done in a manner similar to time-ordered
perturbation theory. Hence, the number of diagrams is larger than in regular
QFT, and the process of integrating over all the vertex positions becomes algebraically
cumbersome at higher orders. Fortunately, it can be automated, but usual Mathematica libraries such
as \texttt{FeynArts} \cite{Hahn:2000kx} and \texttt{FeynCalc} \cite{Shtabovenko:2023idz}
do not support such computations, and require extensions. We describe in the following how we automated the
computation of Feynman diagrams in the shockwave approach.

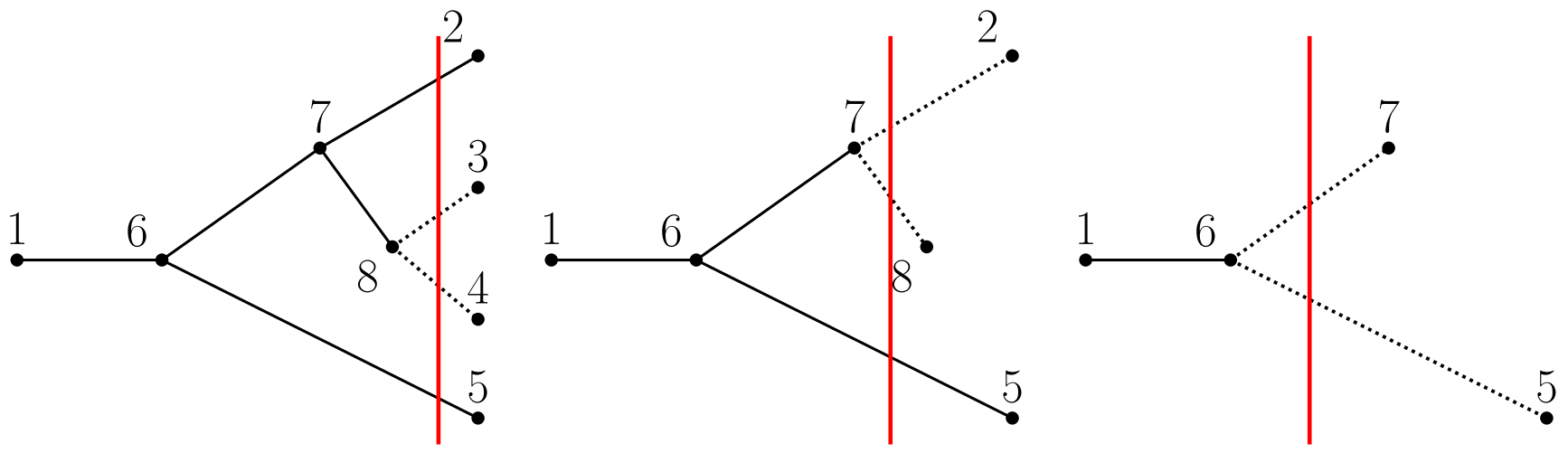
\begin{figure}[htb]
  \centering
  \label{fig:shockwave_position}
  \begin{tikzpicture}[
    dot/.style={circle, fill=black, inner sep=2pt},
    every node/.style={font=\sffamily\large},
    solid line/.style={line width=1.2pt},
    dotted line/.style={line width=1.5pt, dotted},
  ]

  \coordinate (N1) at (0, 0);
  \coordinate (N6) at (2.2, 0);
  \coordinate (N7) at (4.6, 1.7);
  \coordinate (N2) at (7.0, 3.1);
  \coordinate (N8) at (5.7, 0.2);
  \coordinate (N3) at (7.0, 1.1);
  \coordinate (N4) at (7.0, -0.9);
  \coordinate (N5) at (7.0, -2.4);

  \draw[solid line] (N1) -- (N6) -- (N7) -- (N2);
  \draw[solid line] (N6) -- (N5);
  \draw[solid line] (N7) -- (N8);

  \draw[dotted line] (N8) -- (N3);
  \draw[dotted line] (N8) -- (N4);

  \draw[red, line width=1.8pt] (6.4, 3.4) -- (6.4, -2.8);

  \node[dot, label={above:\huge$1$}] at (N1) {};
  \node[dot, label={above left:\huge$6$}] at (N6) {};
  \node[dot, label={above:\huge$7$}] at (N7) {};
  \node[dot, label={below left:\huge$8$}] at (N8) {};
  \node[dot, label={above left:\huge$2$}] at (N2) {};
  \node[dot, label={above:\huge$3$}] at (N3) {};
  \node[dot, label={above:\huge$4$}] at (N4) {};
  \node[dot, label={above:\huge$5$}] at (N5) {};

\end{tikzpicture}
  \begin{tikzpicture}[
    dot/.style={circle, fill=black, inner sep=2pt},
    every node/.style={font=\sffamily\large},
    solid line/.style={line width=1.2pt},
    dotted line/.style={line width=1.5pt, dotted},
  ]

  \coordinate (N1) at (0, 0);
  \coordinate (N6) at (2.2, 0);
  \coordinate (N7) at (4.6, 1.7);
  \coordinate (N2) at (7.0, 3.1);
  \coordinate (N8) at (5.7, 0.2);
  \coordinate (N5) at (7.0, -2.4);

  \draw[solid line] (N1) -- (N6) -- (N7);
  \draw[solid line] (N6) -- (N5);

  \draw[dotted line] (N7) -- (N2);
  \draw[dotted line] (N7) -- (N8);

  \draw[red, line width=1.8pt] (5.15, 3.4) -- (5.15, -2.8);

  \node[dot, label={above:\huge$1$}] at (N1) {};
  \node[dot, label={above left:\huge$6$}] at (N6) {};
  \node[dot, label={above:\huge$7$}] at (N7) {};
  \node[dot, label={below left:\huge$8$}] at (N8) {};
  \node[dot, label={above left:\huge$2$}] at (N2) {};
  \node[dot, label={above:\huge$5$}] at (N5) {};

\end{tikzpicture}
  \begin{tikzpicture}[
    dot/.style={circle, fill=black, inner sep=2pt},
    every node/.style={font=\sffamily\large},
    solid line/.style={line width=1.2pt},
    dotted line/.style={line width=1.5pt, dotted},
  ]

  \coordinate (N1) at (0, 0);
  \coordinate (N6) at (2.2, 0);
  \coordinate (N7) at (4.6, 1.7);
  \coordinate (N5) at (7.0, -2.4);

  \draw[solid line] (N1) -- (N6);

  \draw[dotted line] (N6) -- (N7);
  \draw[dotted line] (N6) -- (N5);

  \draw[red, line width=1.8pt] (3.4, 3.4) -- (3.4, -2.8);

  \node[dot, label={above:\huge$1$}] at (N1) {};
  \node[dot, label={above left:\huge$6$}] at (N6) {};
  \node[dot, label={above:\huge$7$}] at (N7) {};
  \node[dot, label={above:\huge$5$}] at (N5) {};

\end{tikzpicture}
  \caption{
    Illustration of the shockwave dressing algorithm. Each red line shows a possible
    position of the shockwave in the final diagram.
  }
\end{figure}

The first step to automatically generate shockwave diagrams is to dress non-shockwave
diagrams, generated with \texttt{FeynArts}, with all possible insertions of the shockwave.
This is done with a recursive algorithm: starting from the rightmost end of the diagram
and inserting a shockwave, then progressively removing previously dressed propagators
until the entire diagram has been traversed, as depicted in Fig.~\ref{fig:shockwave_position}.
Once the diagrams are generated, the following Feynman rules, in light-cone time-ordered perturbation, are applied:\\
\noindent\textbf{Quark and gluon free propagators:}
\begin{gather}
  \label{eq:propagator_free_quark}
  \begin{aligned}
    G_0^F(x) &= \int \frac{dp^+ d^2 p_\perp}{2p^+ (2\pi)^{3}}
    \exp \left[i x^+ \frac{p_\perp^2 - i \epsilon}{2p^+} - i p^+ x^- - i p_\perp \cdot x_\perp \right] \\
    &\quad \times \bigg\{ \left( p^+ \gamma^- -\frac{p_\perp^2}{2p^+} \gamma^+ + p_\perp\cdot\gamma_\perp\right)
    \left[ \theta(p^+) \theta(x^+) - \theta(-p^+) \theta(-x^+) \right] \\
    &\qquad + i \delta(x^+) \gamma^+ \bigg\},
  \end{aligned} \\[6pt]
  \label{eq:propagator_free_gluon}
  \begin{aligned}
    G_0^{\mu\nu}(x) &= \int \frac{dl^+ d^2 l_\perp}{2l^+(2\pi)^{3}}
    \exp \left[ i x^+ \frac{l_\perp^2 - i \epsilon}{2 l^+} - i l^+ x^- - i l_\perp \cdot x_\perp \right] \\
    &\quad \times \bigg\{ \left( g^{\mu\nu} - \frac{l^\mu n_2^\nu + l^\nu n_2^\mu}{l^+} + \frac{l_\perp^2}{(l^+)^2} n_2^\mu n_2^\nu \right)
    \left( \theta(l^+) \theta(x^+) - \theta(-l^+) \theta(-x^+) \right) \\
    &\qquad - \frac{2 i \delta(x^+)}{l^+} n_2^\mu n_2^\nu \bigg\}.
  \end{aligned}
\end{gather}

\noindent\textbf{Shockwave-fermion interactions:}
\begin{equation}
  \label{eq:shockwave_fermion}
  \begin{aligned}
    \vcenter{\hbox{
      \begin{tikzpicture}[baseline=(a.base)]
        \begin{feynman}
          \vertex (a) at (0,0);
          \vertex (b) at (0.9,0);
          \vertex (c) at (-0.9,0);
          \vertex (a1) at (0.12,0);
          \vertex (e1) at (0.12,-0.85);
          \draw[fill=gray!20] (0,0) ellipse [x radius=0.11, y radius=0.85];
          \diagram* {
            (c) -- [fermion] (a) -- [fermion] (b),
            (a1) -- [draw=none, rmomentum=$p_1$] (e1),
          };
        \end{feynman}
      \end{tikzpicture}
    }}
    &= \int \frac{d^2\vec{p}_1}{(2\pi)^2} V^{ij}(\vec{p}_1)\gamma^+, \\[4pt]
    \vcenter
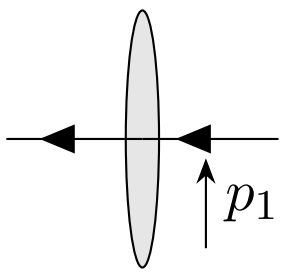
{\hbox{
      \begin{tikzpicture}[baseline=(a.base)]
        \begin{feynman}
          \vertex (a) at (0,0);
          \vertex (b) at (0.9,0);
          \vertex (c) at (-0.9,0);
          \vertex (a1) at (0.12,0);
          \vertex (e1) at (0.12,-0.85);
          \draw[fill=gray!20] (0,0) ellipse [x radius=0.11, y radius=0.85];
          \diagram* {
            (c) -- [anti fermion] (a) -- [anti fermion] (b),
            (a1) -- [draw=none, rmomentum=$p_1$] (e1),
          };
        \end{feynman}
      \end{tikzpicture}
    }}
    &= -\int \frac{d^2\vec{p}_1}{(2\pi)^2} V^{\dagger ji}(-\vec{p}_1)\gamma^+.
  \end{aligned}
\end{equation}

\noindent\textbf{Shockwave-gluon interaction:}
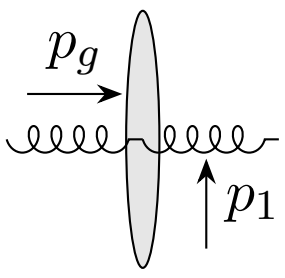
\begin{equation}
  \label{eq:shockwave_gluon}
  \vcenter{\hbox{
    \begin{tikzpicture}[baseline=(a.base)]
      \begin{feynman}
        \vertex (a) at (0,0);
        \vertex (b) at (0.9,0);
        \vertex (c) at (-0.9,0);
        \vertex (a1) at (0.12,0);
        \vertex (e1) at (0.12,-0.85);
        \draw[fill=gray!20] (0,0) ellipse [x radius=0.11, y radius=0.85];
        \diagram* {
          (c) -- [gluon, momentum=$p_g$] (a) -- [gluon] (b),
          (a1) -- [draw=none, rmomentum=$p_1$] (e1),
        };
      \end{feynman}
    \end{tikzpicture}
  }}
  = -\int \frac{d^2\vec{p}_1}{(2\pi)^2} U^{ab}(\vec{p}_1)(4 \pi p^+_g) g^{\mu\nu}_{\perp}.
\end{equation}
All possible $x^+$ orderings of the interaction vertices must be explicitly
resolved. We label each vertex (including the external endpoints for the outgoing and
incoming particles)
with the position $x_i$, and each propagator with the momentum $l_i$. We then build the
exponential factor with the following rules:
\begin{itemize}
  \item Incoming particle of momentum $p_{\text{in}}$ at position $x_{\text{in}}$ accounts
    for $e^{-i x_{\text{in}} \cdot p_{\text{in}}}$
  \item Outgoing particle of momentum $p_{\text{out}}$ at position $x_{\text{out}}$
    accounts for $e^{i x_{\text{out}}
    \cdot p_{\text{out}}}$
  \item Propagator from $x_0$ to $x_1$ carrying a momentum $l$ accounts for $e^{-i l \cdot
    (x_1-x_0)}$, see equations \eqref{eq:propagator_free_quark} and
    \eqref{eq:propagator_free_gluon}.
\end{itemize}
Once this factor is built we can deduce from it the longitudinal and transverse momentum
conservation at each vertex.
The combinations of $\theta$ functions in the propagators, the shockwave vertex positions,
and momentum conservation impose constraints on the ordering of the $x_i^+$ coordinates.
We then generate all possible
orderings of the vertices and keep only the ones verifying the constraints. Finally, the
only remaining step is to perform the integration over the $x_i^+$ for each ordering that
will give the energy denominators for each intermediary state.
\section{Conclusions and Outlooks}
The exclusive diffractive production of a $\pi^+\pi^-$ pair offers a promising avenue to
search for the Odderon by exploiting Pomeron--Odderon interference. Because of the
complexity of computation in the shockwave formalism, we have developed a \texttt{FeynCalc}
add-on that automates the dressing of \texttt{FeynArts} diagrams with shockwave insertions,
and the computation of the amplitudes in light cone perturbation theory.
We successfully reproduced the computation of the $\gamma\to\pi^0\gamma$ impact factor using this
code, and plan to release it upon completion.

Future work will focus on applying this framework to compute the $\gamma\to\pi^+\pi^-$
impact factor,
construct observables, and provide predictions for Pomeron--Odderon interference at EIC and
LHC. More generally, automation will, on the one hand, make it possible to push the accuracy of many diffractive observables~\cite{Boussarie:2019vmk,Boussarie:2024pax,Boussarie:2024bdo,Fucilla:2025kit,Boussarie:2026qzy} to NLO and, on the other, simplify the implementation of complex, already-known NLO diffractive calculations~\cite{Boussarie:2016ogo,Boussarie:2016bkq,Fucilla:2022wcg,Fucilla:2023mkl}.
\printbibliography
\end{document}